\documentclass[final,5p,times,twocolumn]{elsarticle}
\usepackage[T1]{fontenc}
\usepackage{amssymb}
\usepackage{amsmath}
\usepackage{graphicx}
\usepackage[hidelinks]{hyperref}
\usepackage{lineno}
\usepackage{booktabs}
\usepackage{textcomp}
\newcommand{\circled}[1]{\textcircled{\mbox{\scriptsize #1}}}
\setcitestyle{square}

\journal{Nuclear Instruments and Methods in Physics Research, Section A}

\begin{document}
\begin{frontmatter}

\title{Low-loss strip-merging extensions for the RPC chambers of the COMET cosmic-ray veto}

\author[inst1]{V. Raspal\corref{cor1}}
\ead{vincent.raspal@uca.fr}
\author[inst2]{D. Khelifi}
\author[inst2]{M. Gouzevitch}
\author[inst2]{L. Mirabito}
\author[inst2]{C. Combaret}
\author[inst1,inst3]{C. Carloganu}
\cortext[cor1]{Corresponding author.}

\affiliation[inst1]{organization={Université Clermont Auvergne, CNRS/IN2P3, LPCA},
  city={Clermont-Ferrand}, country={France}}
\affiliation[inst2]{organization={Université Claude Bernard Lyon 1, CNRS/IN2P3, IP2I},
  city={Villeurbanne}, country={France}}
\affiliation[inst3]{organization={Toshiko Yuasa Laboratory, CNRS/IN2P3 and KEK},
  city={Tsukuba, Ibaraki}, country={Japan}}

\end{frontmatter}

\section*{Abstract}
The COMET experiment at J-PARC (Japan) searches for coherent muon-to-electron conversion with a single-event sensitivity of $\mathcal{O}(10^{-15})$ in Phase~I.
Cosmic-ray muons, the dominant background, are rejected by a Cosmic Ray Veto (CRV) system based in part on Resistive Plate Chambers (RPCs).
The most exposed region of the CRV will be instrumented with improved RPC (iRPC) chambers developed for the Phase-II upgrade of the CMS experiment, whose Front-End Boards (FEBs) are the dominant cost of the readout system.
We present a low-cost, modular extension board that merges adjacent pickup strips in pairs, allowing the FEB production to be split into two phases while keeping the final fine-segmented readout PCBs from the outset.
The board combines two 50~$\Omega$ strip traces into a 25~$\Omega$ merged trace followed by a logarithmic impedance transition back to 50~$\Omega$, a topology that transmits between 50\% and 100\% of the signal power to the FEB, depending on the power-sharing between the two merged strips, while exactly cancelling echoes between merged strips.
A prototype board, generated with a fully script-based PCB design flow, was validated with \texttt{ngspice} simulations and pulse-injection measurements: the insertion loss is below 1~dB and the echoes are fully suppressed.
These boards enable a phased, cost-effective deployment of the COMET CRV readout electronics.

\section{Introduction}\label{sec:intro}
The COMET experiment at J-PARC aims to observe the charged-lepton-flavor violating coherent conversion of a stopped muon into an electron in a muonic atom, $\mu^- N \rightarrow e^- N$, with a target single-event sensitivity of $\mathcal{O}(10^{-15})$ during Phase~I~\cite{comet_tdr}. This period of data taking will start with low intensity phase (Phase~I-LI) expected in 2028.
The primary signal of Phase~I is a 105~MeV electron track reconstructed in a Cylindrical Drift Chamber; the dominant background capable of mimicking this signal arises from cosmic-ray muons, identified and rejected by a Cosmic Ray Veto (CRV) system based, in particular, on RPC chambers~\cite{santonico1981}.

The most challenging region of the CRV is its front area, exposed to neutron and electromagnetic backgrounds from the upstream target, with simulated hit rates reaching and even exceeding 2~kHz/cm$^2$.
We proposed to equip this area with improved RPC (iRPC) chambers designed for the Phase-II upgrade of the CMS experiment at CERN~\cite{kumari2020improved,CMSMuonTDR} and qualified up to 2~kHz/cm$^2$, but with potential to operate at higher rates.
In these chambers, pickup strips embedded in large PCBs are read out from both ends by sophisticated Front-End Boards (FEBs) hosting FPGA-based TDCs~\cite{Shchablo2021}.
The FEBs represent the largest cost component of the readout system, but also the most complex to produce.

\section{Statement of need and principle}\label{sec:principle}

\begin{figure}[t]
  \centering
  \includegraphics[width=1\linewidth]{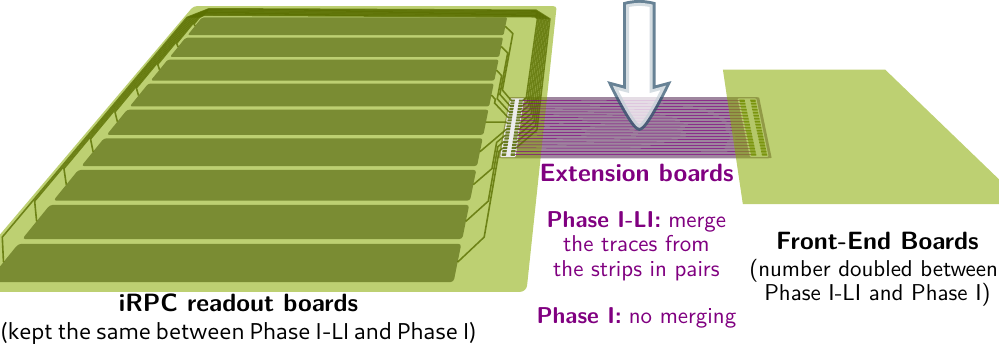}
  \caption{Phased readout strategy.
  The instantaneous luminosity triples from COMET Phase~I-LI to COMET Phase~I.
  All RPC modules and the fine-segmented readout PCBs are built from the beginning; a low-cost extension board merges adjacent strips in pairs during Phase~I-LI and, depending on the background levels measured in Phase~I-LI, could later be replaced by a simple extender, splitting the FEB production into two phases.}
  \label{fig:overview}
\end{figure}

The instantaneous luminosity of COMET will triple between the early Phase~I-LI  stage and the full Phase~I, doubling the required number of readout channels.
A cost-effective strategy is therefore to (1)~build all RPC modules from the beginning, (2)~use fine-segmented readout PCBs from the start, and (3)~interpose a low-cost extension board that merges adjacent strips in pairs during Phase~I-LI, which could later be replaced by a simple extender, depending on the background levels measured in Phase~I-LI (Fig.~\ref{fig:overview}).

\begin{figure}[t]
  \centering
  \includegraphics[width=0.9\linewidth]{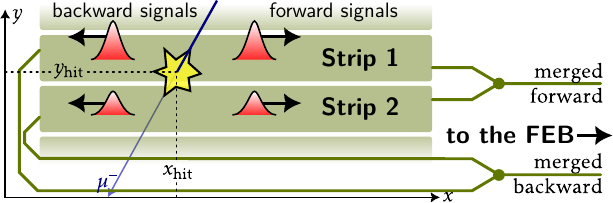}
  \caption{Readout principle of the chosen iRPC chambers.
  Signals are collected at both ends of each strip (forward and backward); the time-of-flight difference gives the longitudinal coordinate $x_\mathrm{hit}$ and the strip number the transverse coordinate $y_\mathrm{hit}$.}
  \label{fig:principle}
\end{figure}

In the chosen iRPC design, readout signals are collected at both ends of each strip (forward and backward).
The time-of-flight difference provides the hit longitudinal coordinate~\cite{kumari2020improved,Shchablo2021}, while the strip number gives the transverse coordinate (Fig.~\ref{fig:principle}).
Merging two input traces into a single output inherently splits the incident signal: only a fraction of each input reaches the FEB, the remainder being reflected back to the input strip and transmitted to the paired strip.
The design must therefore (1) minimize the resulting insertion loss and (2) suppress the signal echoes, in spite of the low amplitude and impulsive nature of RPC signals~\cite{cms2025irpc}, ambient noise, and impedance mismatches.

\section{Merging topology: theory and simulation}\label{sec:theory}

Wilkinson combiners~\cite[Chap.~7]{Pozar2012} classically solve this problem for narrowband sinusoidal signals, but their quarter-wave sections and isolation resistor are unsuited to broadband impulsive signals; in particle detectors, strip grouping has been demonstrated with plain parallel connections~\cite{Saraiva2024}.
The junction studied here instead merges the strips coherently, without any dissipative element, as follows.

\begin{figure}[t]
  \centering
  \includegraphics[width=0.8\linewidth]{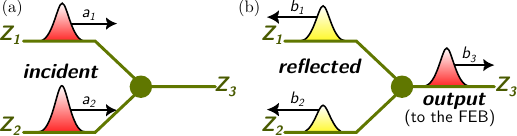}
  \caption{The merging junction.
  (a)~Incident waves of amplitudes $a_1$ and $a_2$ arriving on the strips ($Z_1 = Z_2$) and propagating towards the output line $Z_3$ connected to the FEB.
  (b)~Outgoing waves: $b_1$ and $b_2$ return to the strips and cancel at each meeting, while $b_3 = (a_1+a_2)/2$ is delivered to the FEB.}
  \label{fig:signal_splitting}
\end{figure}

The merging junction combines three transmission lines: two identical strip traces of impedance $Z_1 = Z_2 = 50~\Omega$, and a single output trace of impedance $Z_3$ towards the FEB (Fig.~\ref{fig:signal_splitting}), as in a lossless T-junction~\cite[Chap.~7]{Pozar2012}.
A priori, nothing fixes the value of $Z_3$: the two design goals are to maximize the power delivered to the FEB, and to avoid echoes, which would propagate along the strips and produce later fake hits at the junctions.
Writing $u = Z_3/Z_1$, an incident wave of amplitude $A$ arriving on a single strip sees the parallel combination of the two other lines, $Z_1 u/(1+u)$, hence a reflection coefficient
\begin{equation}\label{eq:gamma}
  \Gamma = -\frac{1}{1+2u},
\end{equation}
and an outgoing amplitude $(1+\Gamma)A$ towards the FEB.
The power fraction delivered to the FEB, $(1+\Gamma)^2/u = 4u/(1+2u)^2$, is maximized for $u = 1/2$, i.e.
\begin{equation}\label{eq:optimum}
  Z_3 = \frac{Z_1}{2} = 25~\Omega,
  \qquad
  \Gamma = -\frac{1}{2}.
\end{equation}
This choice is mismatched with respect to the 50~$\Omega$ input of the FEB; a logarithmic impedance transition~\cite[Chap.~5]{Pozar2012} is therefore integrated at the output of the merged traces (Section~\ref{sec:board}).

A muon, however, often deposits charge on both strips of a pair, so the general case to consider is that of two synchronous incident waves of amplitudes $a_1$ and $a_2$ on the two strips (Fig.~\ref{fig:signal_splitting}a).
At the optimum, linearity of the junction turns the single-wave analysis above into a simple coherent adder:
\begin{equation}\label{eq:adder}
  b_1 = \frac{a_2 - a_1}{2},
  \qquad
  b_2 = \frac{a_1 - a_2}{2},
  \qquad
  b_3 = \frac{a_1 + a_2}{2},
\end{equation}
where $b_1$ and $b_2$ are the waves returning to the strips and $b_3$ the wave leaving towards the FEB.
Two conclusions follow.

\textbf{No echoes.}
The waves returning to the strips, $b_1$ and $b_2$, are exactly opposite; they travel along the strip pair and meet at every half round trip at the junctions at both ends of the merged pair, where they cancel exactly.
The antisymmetric component $(a_1 - a_2)$, which carries the echo potential, never reaches the FEB.

\textbf{Insertion loss between 0 and 3~dB.}
The fraction of the incident power delivered to the FEB depends on the sharing of the signal between the two strips.
Writing the power-sharing as $f$ and $1-f$ ($a_1 = A\sqrt{f}$, $a_2 = A\sqrt{1-f}$), the efficiency is
\begin{equation}\label{eq:efficiency}
  \eta = \frac{P_\mathrm{FEB}}{P_\mathrm{inc}}
       = \frac{(a_1+a_2)^2}{2\,(a_1^2+a_2^2)}
       = \frac{1}{2} + \sqrt{f\,(1-f)}.
\end{equation}
A hit on a single strip ($f=1$) gives $\eta = 50\%$, the worst case corresponding to the single-wave analysis above.
Two identical in-phase hits ($f=1/2$) give $\eta = 100\%$, the merger being the time-reversed image of a perfectly matched splitter.
Even for a 2:1 power imbalance between the strips ($f=2/3$), $\eta$ remains at 97.1\% ($-0.13$~dB).
For comparison, a naive parallel connection of the two strips on a single 50~$\Omega$ line ($u=1$), as used in the signal-merging boards of Ref.~\cite{Saraiva2024}, delivers only $8/9$ of the power of the optimum topology, i.e.\ a fixed 0.5~dB penalty whatever the power-sharing, with a worst case of $-3.5$~dB for a hit on a single strip; more importantly, it does not cancel the echoes, which the proposed topology does by construction.

\begin{figure}[t]
  \centering
  \includegraphics[width=0.9\linewidth]{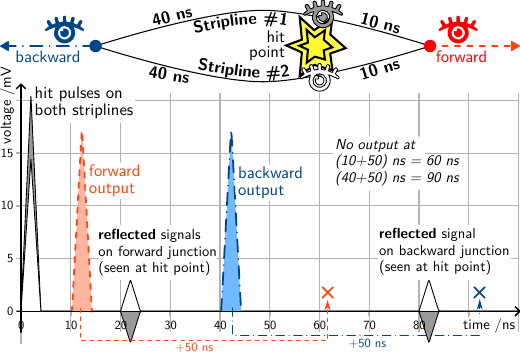}
  \caption{\texttt{ngspice} simulation of the merging system for a 2/3--1/3 power-sharing between the strips.
  Top~-- Geometry and timing: the hit point sits at 4/5 of the strip pair, 10~ns from the forward junction and 40~ns from the backward one.
  Bottom~-- Simulated waveforms: hit pulses on the two strips (20.41 and 14.43~mV), forward and backward outputs towards the FEB (both 17.4~mV), reflected signals at the hit point (20 and 80~ns), and no output at 60 and 90~ns, where the echoes cancel.}
  \label{fig:simulation}
\end{figure}

An \texttt{ngspice}~\cite{ngspice} simulation of the complete system illustrates these predictions (Fig.~\ref{fig:simulation}) for a total deposited power of 25~\textmu W shared between the two strips in proportions 2/3 and 1/3.
Each strip carries half of its power towards each junction, i.e.\ 8.33 and 4.17~\textmu W per junction per strip, which on the 50~$\Omega$ strip lines corresponds to incident amplitudes of 20.41~mV and 14.43~mV at each junction.
The forward and backward outputs, both of amplitude 17.4~mV on the merged 25~$\Omega$ lines, i.e.\ 12.11~\textmu W each ($V^2/Z$), deliver the expected $(a_1+a_2)/2$ to the FEB: 24.22 out of 25~\textmu W, i.e.\ 97.1\% of the incident power; after the logarithmic transition to the 50~$\Omega$ FEB line, the same power corresponds to an amplitude of about 24.6~mV.
The reflected signals are seen at the hit point at 20 and 80~ns, but produce no output towards the FEB at 60 and 90~ns: the echoes cancel exactly, and slowly vanish due to the lossiness of the real traces.

\section{Board design and production}\label{sec:board}

\begin{figure}[t]
  \centering
  \includegraphics[width=1.0\linewidth]{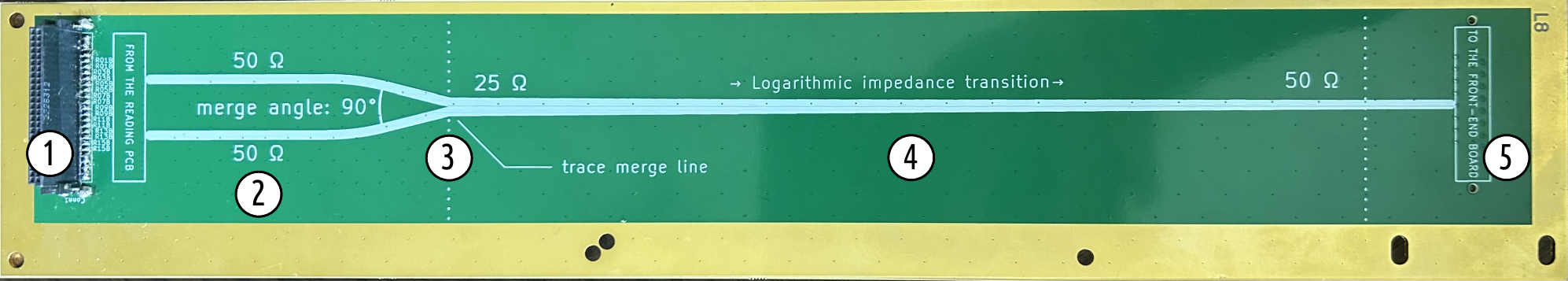}
  \caption{Photograph of the extension board.
  \protect\circled{1}~Erni connector to the iRPC (both ends of each strip); \protect\circled{2}~the 50~$\Omega$ traces run to the merge points \protect\circled{3}, where they are combined in pairs into 25~$\Omega$ traces; \protect\circled{4}~logarithmic impedance transition back to 50~$\Omega$ to match the FEB input; \protect\circled{5}~FEB connector on the back.
  All traces are striplines on internal copper layers sandwiched between ground planes.}
  \label{fig:board}
\end{figure}

The extension board (Fig.~\ref{fig:board}) routes the 50~$\Omega$ strip traces from the iRPC connector to merge points where they are combined in pairs into 25~$\Omega$ traces, whose impedance is then logarithmically transitioned back to 50~$\Omega$ to match the FEB input impedance.
All traces are stripline-type on internal copper layers, sandwiched between ground planes, enabling precise impedance control and immunity to noise and radiation; a ground via grid minimizes inductive effects and crosstalk.
The layer stackup is summarized in Table~\ref{tab:stackup}.

\begin{table}[t]
  \caption{Layer stackup of the extension board.
  Copper layers are 1~oz; the outer layers are plated.
  The total press thickness is 1.54~mm, for a finished board thickness of $(1.60\pm0.10)$~mm.
  The laminates are Panasonic Megtron~6 materials.
  In this configuration, strip widths of 0.165~mm and 0.524~mm yield characteristic impedances of 50~$\Omega$ and 25~$\Omega$, respectively.}
  \label{tab:stackup}
  \centering
  \small
  \begin{tabular}{lllc}
    \toprule
    Layer & Function & Material & Thick.\ (mm) \\
    \midrule
    L1 & connector pads & plated Cu & 0.036 \\
       & prepreg & R5670G$^\dag$ & 0.071 \\
    L2 & ground plane & 1~oz Cu & 0.032 \\
       & core dielectric & R5775G$^\ddag$ & 0.250 \\
    L3 & signal stripline & 1~oz Cu & 0.032 \\
       & prepreg & R5670G$^\dag$ & 0.139 \\
    L4 & ground plane & 1~oz Cu & 0.032 \\
       & core dielectric & R5775G$^\ddag$ & 0.400 \\
    L5 & ground plane & 1~oz Cu & 0.032 \\
       & prepreg & R5670G$^\dag$ & 0.139 \\
    L6 & signal stripline & 1~oz Cu & 0.032 \\
       & core dielectric & R5775G$^\ddag$ & 0.250 \\
    L7 & ground plane & 1~oz Cu & 0.032 \\
       & prepreg & R5670G$^\dag$ & 0.071 \\
    L8 & connector pads & plated Cu & 0.036 \\
    \bottomrule
  \end{tabular}\\
  \smallskip\footnotesize
  $^\dag$~Panasonic R5670G (1080).\quad
  $^\ddag$~Panasonic R5775G.
\end{table}

The board was designed and generated using \texttt{kicad-pycbnew}, an open-source Python library enabling fully script-based PCB production~\cite{raspal2026kicadpycbnew}.
The library automates the creation of KiCad-compatible \texttt{.kicad\_pcb} files; for this board it allowed precise placement of the signal traces, the logarithmic impedance transitions, and the structured ground via grids, while ensuring reproducibility and substantially reducing design time.

\section{Experimental validation}\label{sec:results}

Two properties of the merging scheme were validated on a test bench: the suppression of the echoes, and the signal loss of the merging hardware.

\begin{figure}[t]
  \centering
  \includegraphics[width=0.85\linewidth]{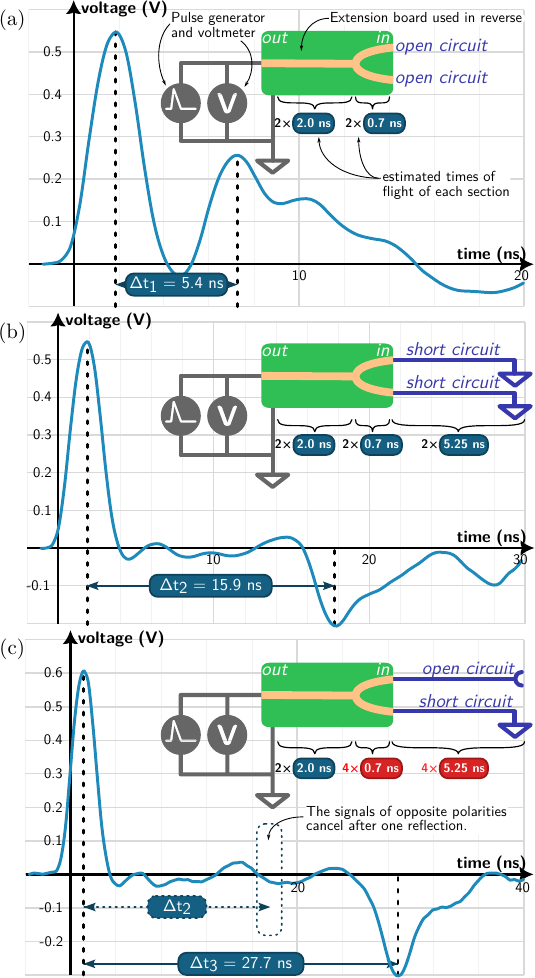}
  \caption{Echo demonstration with the extension board used in reverse, the generator being connected to the FEB side (merged traces) and loads to the strip side, with terminations (a)~open/open, (b)~short/short, and (c)~open/short.
  Open circuits reflect with preserved polarity, short circuits with reversed polarity.
  In (c), the halves reflected with opposite polarities cancel at the junction, and the twice-reflected halves emerge in phase as a full-amplitude pulse delayed by two extra arm traversals (27.7~ns against 15.9~ns in~(b)).}
  \label{fig:reflection_experiments}
\end{figure}

To validate the echo cancellation, the extension board was used in reverse, with the generator connected to the FEB side (merged traces) and the loads to the input side (paired strips).
Three termination configurations were tested: open/open, short/short, and open/short (Fig.~\ref{fig:reflection_experiments}).
The open/short configuration makes the demonstration explicit (Fig.~\ref{fig:reflection_experiments}c).
After the split, the halves reflected by the open and short terminations return to the junction with opposite polarities and cancel: no output is produced.
The two halves then continue onto the opposite arms, are reflected once more, both with inverted polarity, and meet again at the junction in phase: a full-amplitude, inverted pulse emerges after two extra traversals of the arms.
This single measurement shows that contributions of opposite polarity do not emerge from a merge, while equal in-phase contributions recombine into the full signal, as predicted in Section~\ref{sec:theory}.

\begin{figure}[t]
  \centering
  \includegraphics[width=0.90\linewidth]{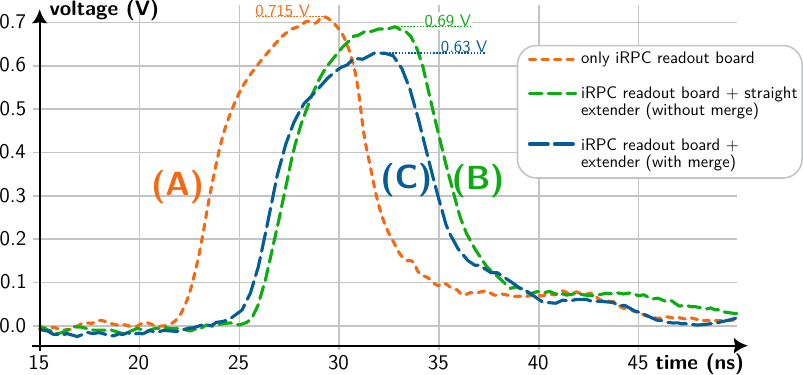}
  \caption{Pulse-injection measurements through the complete chain.
  A 1~V pulse was injected at one 50~$\Omega$ output of the assembly and measured at the other one for three configurations: readout board alone \textsf{(A)}, with a straight extender board without merging junctions \textsf{(B)}, and with the merger \textsf{(C)}, the signal then performing a full split-merge round trip.
  The merging hardware reduces the peak amplitude by 0.8~dB with respect to \textsf{(B)}.}
  \label{fig:pulse_injection}
\end{figure}

The insertion loss of the merging hardware was measured by injecting a 1~V pulse at one of the two 50~$\Omega$ outputs of the assembly and recording the signal at the other one, in three configurations (Fig.~\ref{fig:pulse_injection}).
Here, a strip denotes the whole readout unit: strip, traces on the readout PCB, and one connector at each end.
\textsf{(A)} the readout board alone, the generator being connected to one end of a strip (forward) and the oscilloscope to the other end (backward);
\textsf{(B)} a companion board of the same design as the merger but without the merging junctions, i.e.\ a simple 30~cm extender with 50~$\Omega$ constant-impedance traces and the same two connectors, inserted between the readout board and the oscilloscope;
\textsf{(C)} with the merger, in which the signal travels through the logarithmic transition, splits at the forward junction, traverses both strips, merges coherently at the backward junction and exits through the second logarithmic transition.

Configuration \textsf{(C)}, being lossless and matched by design, directly measures the loss of the merging hardware.
Since the extender traces have the same length in configurations \textsf{(B)} and \textsf{(C)}, the difference between the two isolates the logarithmic transitions and the split and merge events.
The measured peak amplitudes are 0.715~V \textsf{(A)}, 0.69~V \textsf{(B)} and 0.63~V \textsf{(C)}.
Configurations \textsf{(A)} and \textsf{(B)} differ by only 0.3~dB, showing that the passive routing of the extension board is nearly transparent.
The merging chain adds a further 0.8~dB with respect to~\textsf{(B)} (1.1~dB with respect to~A).
In the final installation, the signal crosses only one logarithmic transition and one junction per side, so the effective loss in the detector is smaller than in this round-trip measurement.
This loss is additional to the topological factor of Eq.~\eqref{eq:efficiency}: the split-merge hardware itself is theoretically lossless when both strips carry coherent signals, and the measured 0.8~dB is attributed to the logarithmic transitions, the merged 25~$\Omega$ sections, and the dispersion of the impulsive signal, whose broadened fronts reduce the peak amplitude even when the energy is conserved.

\section{Conclusions}\label{sec:conclusion}
This work presents a low-cost, modular solution for merging RPC strip signals in the COMET CRV system.
Leveraging impedance-matched logarithmic transitions and an echo-cancelling topology, we achieved an insertion loss below 1~dB and full suppression of signal echoes, validated by both \texttt{ngspice} simulations and experimental tests.
Because the merger adds the strip signals coherently, the fraction of the signal power delivered to the FEB ranges from 50\% (hit on a single strip) to 100\% (balanced sharing), so the effective loss in the detector remains far below the 3~dB single-strip bound.
Validated by simulations and experimental tests, the extension boards, designed using script-based PCB automation, can be installed between the iRPC chambers and the FEBs for the implementation of the COMET cosmic ray veto, with potential applications in other detector systems.

\bibliographystyle{elsarticle-num}
\bibliography{reference}

@misc{raspal2026kicadpycbnew,
    title={kicad-pycbnew: A Python Framework for Automated, High-Precision PCB Design in Particle Detector Instrumentation},
    author={Raspal, V.},
    year={2026},
    eprint={2609.27522},
    archivePrefix={arXiv},
    primaryClass={physics.ins-det},
    doi={10.48550/arXiv.2609.27522},
}

@article{comet_tdr,
    author = {{COMET Collaboration} and Abramishvili, R. and others},
    title = "{COMET Phase-I technical design report}",
    journal = {Progress of Theoretical and Experimental Physics},
    volume = {2020},
    pages = {033C01},
    year = {2020},
    doi = {10.1093/ptep/ptz125},
    eprint = {1812.09018},
    archivePrefix = {arXiv},
    primaryClass = {physics.ins-det}
}

@article{santonico1981,
  author  = {Santonico, R. and Cardarelli, R.},
  title   = {Development of resistive plate counters},
  journal = {Nucl. Instrum. Methods},
  volume  = {187},
  number  = {2},
  pages   = {377--380},
  year    = {1981},
  doi     = {10.1016/0029-554X(81)90363-3}
}

@article{kumari2020improved,
  author  = {Kumari, P. and others},
  title   = {Improved-{RPC} for the {CMS} muon system upgrade for the {HL-LHC}},
  journal = {J. Instrum.},
  volume  = {15},
  number  = {11},
  pages   = {C11012},
  year    = {2020},
  note    = {On behalf of the CMS Collaboration},
  doi     = {10.1088/1748-0221/15/11/C11012},
  eprint  = {2005.11396},
  archivePrefix = {arXiv}
}

@techreport{CMSMuonTDR,
  author      = {{CMS Collaboration}},
  title       = {The Phase-2 Upgrade of the {CMS} Muon Detectors},
  institution = {CERN},
  address     = {Geneva},
  number      = {CERN-LHCC-2017-012; CMS-TDR-016},
  year        = {2017}
}

@article{Shchablo2021,
  author  = {Shchablo, K. and others},
  title   = {Front-end electronics for {CMS} {iRPC} detectors},
  journal = {J. Instrum.},
  volume  = {16},
  pages   = {C05002},
  year    = {2021},
  doi     = {10.1088/1748-0221/16/05/C05002}
}

@book{Pozar2012,
  author    = {Pozar, David M.},
  title     = {Microwave Engineering},
  edition   = {4th},
  publisher = {Wiley},
  address   = {Hoboken, NJ},
  year      = {2012}
}

@article{Saraiva2024,
  title   = {New readout scheme for large area timing \& position {RPCs}},
  journal = {Nuclear Instruments and Methods in Physics Research Section A},
  volume  = {1068},
  pages   = {169803},
  year    = {2024},
  doi     = {10.1016/j.nima.2024.169803},
  author  = {Saraiva, Jo\~{a}o and Blanco, Alberto}
}

@misc{ngspice,
  author       = {{ngspice developers}},
  title        = {{Ngspice User's Manual, Version 42}},
  howpublished = {\url{https://ngspice.sourceforge.io/docs/ngspice-manual.pdf}},
  year         = {2022},
  note         = {Simulation engine embedded in KiCad}
}

@article{cms2025irpc,
  title={Space resolution measurement and threshold calibration of the iRPC detector},
  author={Gouzevitch, M and {\c{C}}a{\c{c}}a, E and Peqini, Klaudio and Mirabito, Laurent and Balleyguier, L and Galbit, G and Tytgat, Michael and Amarilo, K Mota and Samalan, Amrutha and Skovpen, Kirill and others},
  journal={Nuclear Instruments and Methods in Physics Research Section A: Accelerators, Spectrometers, Detectors and Associated Equipment},
  pages={171125},
  year={2025},
  publisher={Elsevier}
}

\end{document}